# HexaMSH: a Gmsh-based tool for semi-automatic structured hexahedral meshing of CAD models

**Author:** Julien Eustache[1]

[1] Ph.D. Engineer at MFP Michelin, Cébazat, France; julien.chapelat@michelin.com

**Keywords:** hexahedral meshing, multiblock, blocking, defeaturing, transfinite interpolation, Gmsh, OpenCASCADE, finite element analysis

## Abstract

Fully automatic generation of all-hexahedral meshes for arbitrary CAD models remains an open problem, yet structured (or quasi-structured) hexahedral meshes are still required in many finite element analyses, for instance for nearly incompressible materials, material orientation carried by the element frame, large models where the number of degrees of freedom must be kept low, or standardized meshes suitable for repeatable post-processing. Industrial practice therefore relies on manual multiblock strategies. We present HexaMSH, an open-source Python tool built on the Gmsh API and its graphical interface, that helps an engineer turn an arbitrary geometry (CAD model) into a conforming structured hexahedral mesh. HexaMSH combines (i) CAD defeaturing operations that act on the boundary surfaces only, (ii) a set of projection, splitting and merging operations that partition the geometry into six-faced blocks, (iii) the automatic transfinite meshing of these blocks by Gmsh, and (iv) a replay script that records every operation and can be re-executed on any geometry with the same topology. HexaMSH requires about as much human time as comparable commercial tools, but it is open, scriptable and designed for collaboration.

## Context

### Why hexahedral meshes?

Despite decades of research, there is still no robust algorithm that automatically produces an all-hexahedral mesh of an arbitrary solid (Pietroni et al., 2023). Tetrahedral meshing is fully automatic, and many applications could happily stop there. Several situations, however, call for hexahedra:

- **Incompressibility and locking.** Hexahedral elements handle (nearly) incompressible behavior and avoid numerical locking without resorting to more complex finite element formulations (Hughes, 1987; Belytschko et al., 2014); all-hexahedral meshes have also been reported to be more accurate than tetrahedral ones for a comparable number of nodes (Benzley et al., 1995).
- **Material orientation.** A well-shaped hexahedron naturally carries an orthonormal local frame, which is convenient to attach anisotropic material directions to each element in some solvers.
- **Model size.** For large geometries, hexahedra drastically limit the number of degrees of freedom compared with an automatic tetrahedral mesh of equivalent accuracy. In industrial design, the trade-off between computation time and machine resources remains a daily concern.
- **Controlled and reproducible meshes.** Users can impose a mesh topology that is regular and customized, whereas automatic tetrahedral meshes are essentially arbitrary and prevent standardized post-processing.

- **Matching interfaces.** Some faces must be forced to be structured quadrangular meshes so that they can be glued to other meshes.
- **Finite volumes.** Structured meshes are the standard input of many finite volume solvers, such as those used in CFD.

## Hex-dominant meshing

Hex-dominant meshing is an attractive intermediate route, but it is not yet mature. Methods starting from a tetrahedral mesh (Meshkat and Talmor, 2000), based on field-guided polyhedral agglomeration (Gao et al., 2017) or on global parametrization (Sokolov et al., 2017) produce meshes that still contain a significant share of non-hexahedral elements. Octree-based approaches, such as Hexotic by Distene (Maréchal, 2009), handle sharp features only approximately, and polycube methods (Tarini et al., 2004; Gregson et al., 2011) are restricted to shapes that can be well approximated by a polycube. Gmsh already offers quasi-structured quadrilateral meshing of CAD surfaces (Reberol et al., 2021). For the current status of Gmsh's hexahedral-dominant volume-meshing developments, see the Gmsh development documentation (Geuzaine and Remacle, n.d.); as development documentation, it may change over time (`Mesh.Algorithm = 9` and `Mesh.Algorithm3D = 9`).

## Structured meshing strategies

To obtain a purely structured hexahedral mesh, two families of methods are used in practice:

- **sweeping** (Shepherd and Johnson, 2008), which extrudes a source surface mesh through the volume,
- **blocking** (multiblock), in which the geometry is partitioned into topological cubes, each of them being meshed by transfinite interpolation (Gordon and Hall, 1973; Thompson et al., 1985).

Both work reliably, but they are essentially manual. Interactive pipelines such as ANSYS ICEM CFD (ANSYS, Inc., 2026) build a virtual blocking on top of the whole CAD, which avoids cleaning the geometry but requires building every block manually, a tedious task in itself. Abaqus/CAE (Dassault Systèmes, 2016) allows partitioning the geometry into cells, but offers limited defeaturing and less direct manipulation of the underlying geometric entities, while its automatic detection of sweepable regions is not restricted to structured hexahedra, which can be an advantage or a drawback depending on the need. Altair HyperMesh (Altair Engineering, 2022) offers comparable semi-automatic tools.

# Overview

## Approach

HexaMSH is an engineering tool that reuses the technological bricks already available in Gmsh (Geuzaine and Remacle, 2009) and in the OpenCASCADE kernel (see Open CASCADE SAS (n.d.) for an overview of OCCT) to partition any geometry into a blocking, then to mesh this blocking automatically with the transfinite algorithms of Gmsh. Gmsh itself is, by design, not a multiblock mesh generator (Geuzaine and Remacle, 2024), and HexaMSH fills this gap. Because Gmsh meshes the exact geometric entities of the CAD, the geometry must often be cleaned before partitioning; this is the object of the next section. The overall workflow is summarized in Figure 1.

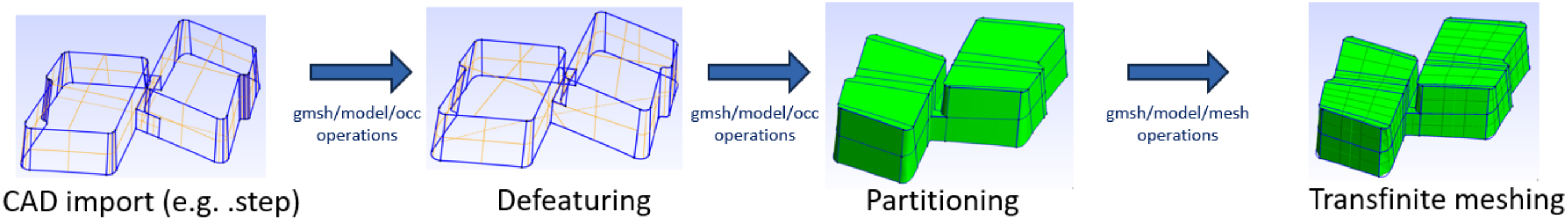

*Figure 1. Overview of the HexaMSH workflow.*

## Statement of need

HexaMSH targets simulation engineers and researchers who must produce structured hexahedral meshes of real CAD geometries, for one of the reasons listed above, and for whom no fully automatic tool exists. Commercial multiblock tools solve this problem, but they are closed, tied to a licence and difficult to extend or to embed in research workflows. HexaMSH brings, in an open-source (BSD-3) Python package, (i) defeaturing and blocking operations acting on the same Gmsh/OpenCASCADE entities, (ii) a replay script, written in a general-purpose language, that can be edited, versioned and re-executed on parametric variants of a model, and (iii) a code base that researchers can read, modify and extend, for instance to test new partitioning strategies.

# Defeaturing

Defeaturing is not always necessary, but when it is, it conditions everything else, since Gmsh meshes the *exact* CAD entities (points, curves and surfaces in the sense of Gmsh): a tiny fillet or a sliver surface would propagate into the mesh. Defeaturing operators for simulation are surveyed by Thakur et al. (2009); HexaMSH implements entity-based operators (face and edge merging, face removal and reconstruction), driven manually by the user rather than by automatic feature recognition. HexaMSH requires two families of operations: *merging* neighboring entities, and *removing then rebuilding* a group of entities. Merging two surfaces removes the curve separating them (and the two extreme points of that curve if possible), and merging two curves removes the point separating them.

A key design choice is that HexaMSH discards the solid volumes at start-up and works exclusively on the boundary surfaces, which are assembled into volumes only at the end. Boolean operations on surfaces are considerably cheaper than on solids (this was observed with the Open CASCADE Technology (OCCT) kernel used by Gmsh, and note that this observation may not carry over to other CAD kernels), and removing or replacing an entity does not generate fragments, so these operations are fast.

The main difficulty when merging is to preserve the properties of the merged entities, in particular their curvature. HexaMSH therefore inserts temporary guide points, sampled on the surfaces and curves to be merged, to steer the filling of the new surface (or the interpolation of the new curve) toward the original shape; the guide points are deleted once the new entity is built. When several surfaces are removed and the region is rebuilt from scratch, curvature information is necessarily lost, and this operation must therefore be used with care. Figure 2 illustrates the defeaturing of a patch with a comparison between merging and rebuilding.

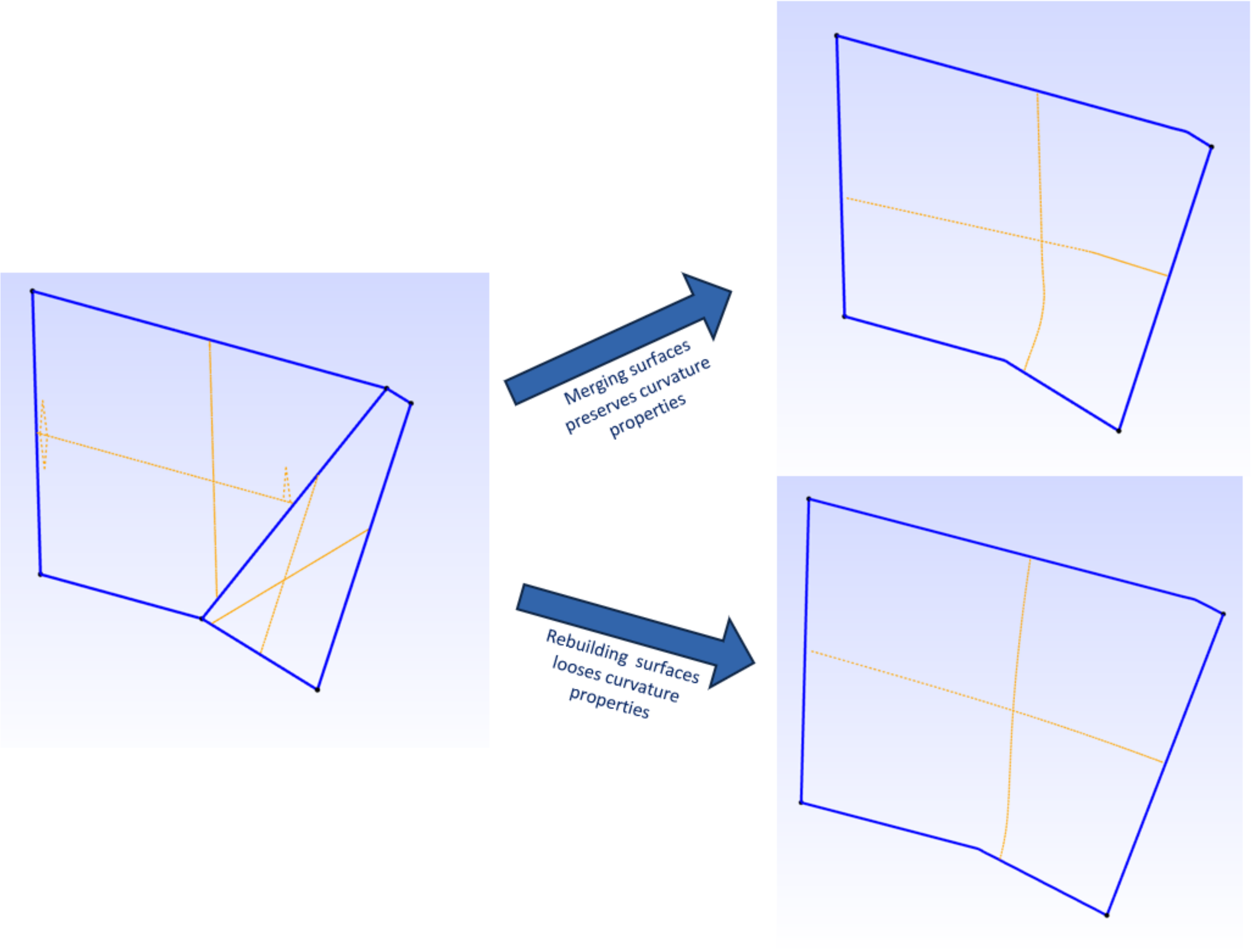

*Figure 2. Focus on a two-surfaces defeaturing. Merging versus rebuilding: the output surface curvature is not the same.*

On the other hand, it is sometimes much easier to remove surfaces and rebuild manually them a posteriori, as exposed in Figure 3, instead of merging when there are multiple coplanar surfaces with multiple adjacent curves.

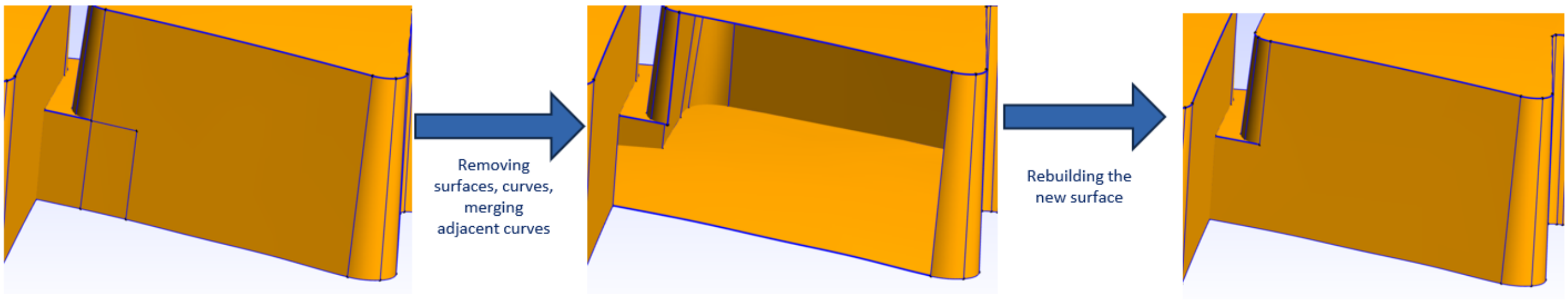

*Figure 3. Rebuilding a new surface is sometimes easier and faster than merging adjacent ones.*

## Partitioning

Partitioning is the step that determines the quality of the final structured mesh. The user must therefore act with the physics to be simulated in mind: block boundaries should follow the regions of strong gradients, interfaces and load paths.

## Elementary operations

Partitioning essentially consists of **projections** and **cuts**: projecting points onto curves (and therefore onto the adjacent surfaces), projecting curves or surfaces onto surfaces, cutting a surface by a curve, or cutting volumes (actually virtual volumes as they do not physically exist) by a plane or a surface. These operations are exposed in the GUI and documented individually. Examples are shown in Figure 4. Cutting along a curvature on a curved surface is delicate: the OpenCASCADE fragment operation may fail, even when many guide points are provided, because of tolerance issues. In such cases, HexaMSH prefers to delete the curved surface and rebuild two surfaces on either side of the cutting curve.

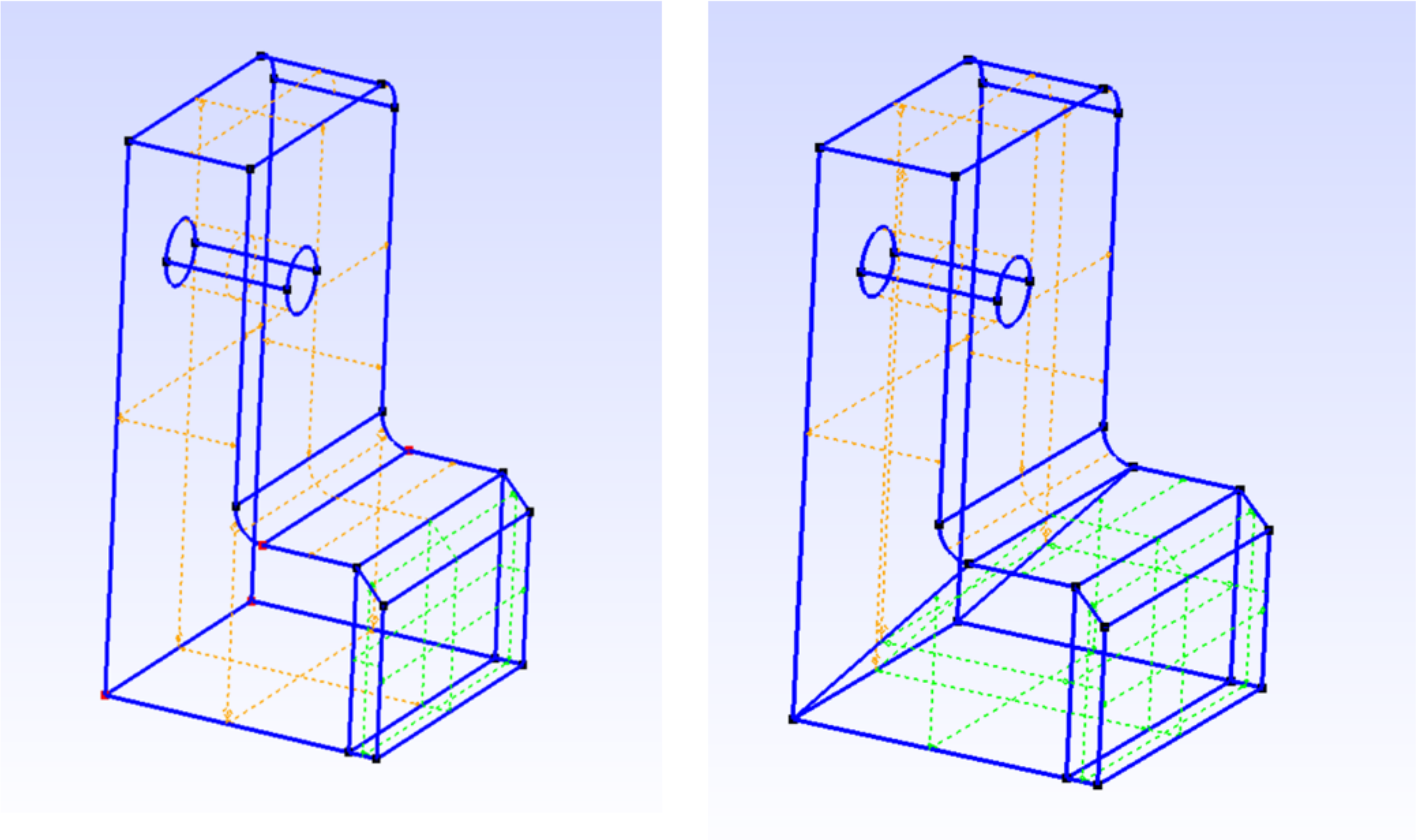

*Figure 4. Split the geometry by a surface defined by a point loop.*

## Controlling the cost of fragmentation

Boolean fragmentation is the most expensive operation of the pipeline, and its cost grows quickly with the number of entities involved. HexaMSH therefore tries to involve the minimum number of entities in each fragment. The candidate surfaces are selected in three successive stages of increasing cost and accuracy: a filter on axis-aligned bounding boxes, a filter based on a point cloud sampled on the surfaces and queried with a k-d tree (Bentley, 1975), and finally an exact OpenCASCADE minimum-distance computation, which is run in parallel on the remaining candidates. For an identical number of entities, it is much more efficient to spend time in the distance computation than in the fragmentation, one profiling example is given in Table 1.

| Filter configuration | Function | Calls | Total time (s) | Time per call (s) |
| --- | --- | ---: | ---: | ---: |
| With `getDistance()` | `fragment` | 116 | 2.24 | 0.01931 |
| With `getDistance()` | `getDistance` | 12 | 0.3081 | 0.02567 |
| Without `getDistance()` | `fragment` | 116 | 16.26 | 0.1402 |

*Table 1. Profiling results for partitioning multiple surfaces, with and without the `getDistance()` filter (cProfile, visualized with Snakeviz).*

Along the same lines, many **small** cuts, for instance defined by four points forming a simple plane, are more efficient than a few large cuts, which involve many entities at once. Of course, the machine time saved must be weighed against the human time needed to define more cuts.

## Reaching four-sided surfaces

The goal of partitioning is to obtain surfaces bounded by exactly four curves, from which volumes with six such faces can be built; these six-faced volumes are the blocks. Surfaces with more than four curves must be split. Surfaces with three curves can be split into quadrilaterals by adding the midpoints of the edges and the barycenter, which handles all configurations (the split triangle operation); the same idea, propagated through a five-faced wedge, turns a wedge into hexahedral blocks. O-grid topologies could be considered in the future. Figure 5 shows this treatment.

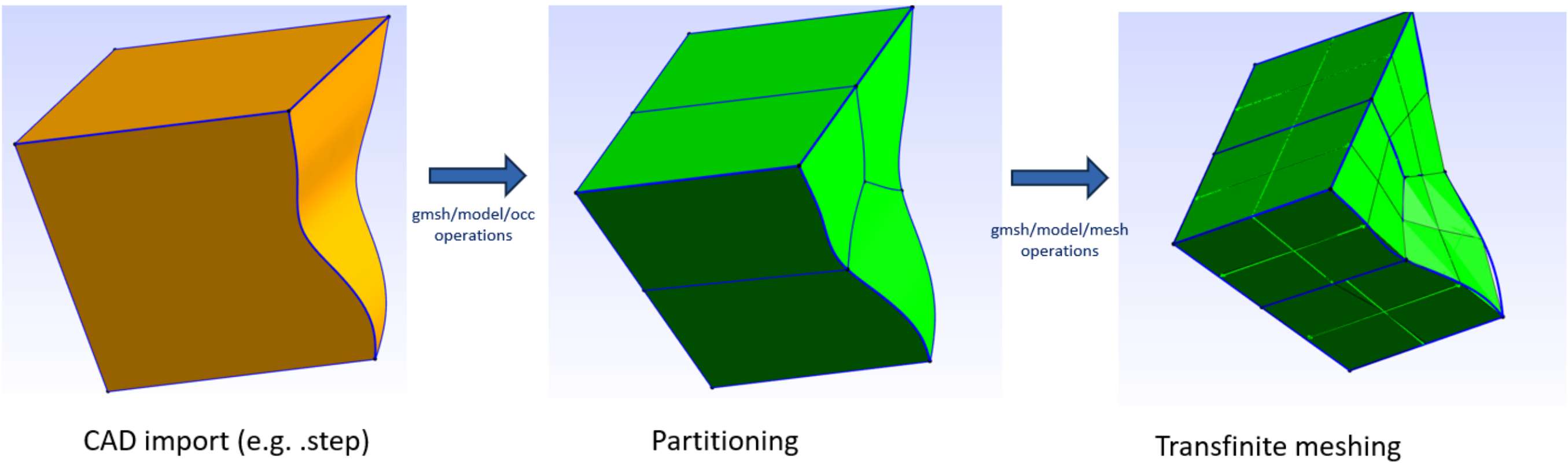

*Figure 5. Wedge processing. HexaMSH automatically splits a wedge block into three hexahedral sub-blocks that can then be meshed.*

## Block detection

Blocks are detected purely from the topology of the boundary representation. Only surfaces bounded by four curves are considered, and two surfaces are adjacent when they share a curve. For every pair of non-adjacent surfaces, the surfaces adjacent to both form a candidate belt; if it contains exactly four surfaces, the six surfaces are retained as a block when they involve exactly twelve distinct curves, each shared by exactly two of them. Each block is then closed into a volume, and its surfaces turn green in the GUI. This test is topological: it guarantees that a block can be meshed by the transfinite method, but not that the resulting elements are well shaped, which remains the user's responsibility.

## From blocks to mesh

Once the partitioning is completed and every block is identified, HexaMSH generates the volumes from the closed groups of six four-sided surfaces and relies on the automatic transfinite algorithms of Gmsh. To initialize the structured mesh, five nodes are imposed on every curve, which guarantees at least four elements per edge. The user can then set n nodes on a curve; the setting is propagated to the opposite curves of the block, and, from block to block, to all the curves that must have the same discretization for the transfinite method to be applicable. The resulting mesh is conforming across blocks. An example is given in Figure 6.

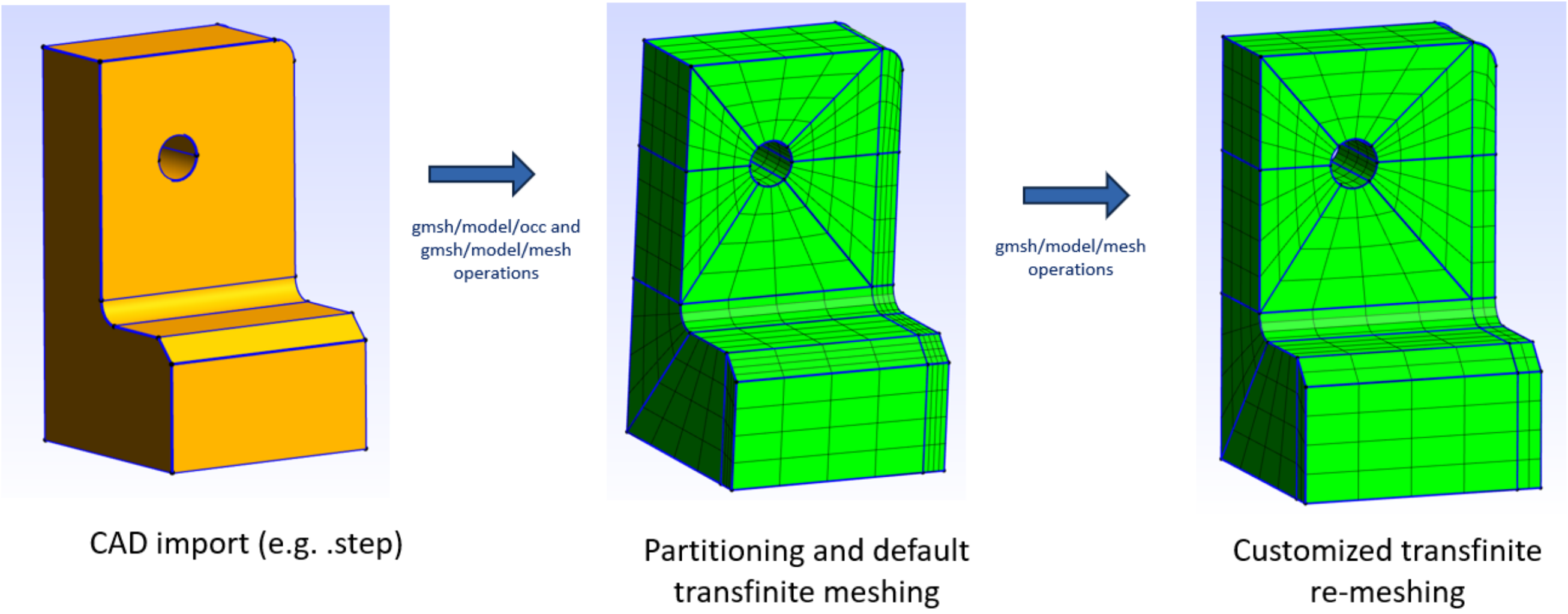

*Figure 6. Remeshing with a customized number of nodes on edges.*

# GUI

Manual manipulations are performed in the Gmsh GUI, which is efficient at displaying the CAD and at refreshing it after every operation. Entities are selected interactively with the FLTK (Fast Light Toolkit) selection tools of Gmsh (FLTK Project, n.d.). Operations are triggered by Python keyboard shortcuts, which in our experience give a good user experience, although buttons could be added to the Gmsh interface in the future.

A color code provides continuous feedback. Surfaces are **orange** by default, and turn **green** when they belong to a block that can be meshed by the transfinite method; the user's goal is to make all surfaces green. The current selection is shown in **red**, and a double-click ends the selection (a right-click removes an entity from it). Blocks can be shown or hidden according to whether they are meshable or not, which allows meshing only the meshable blocks; conversely, the mesh cannot be generated as long as visible surfaces or blocks are not meshable, i.e. as long as the blocking is unfinished. Interactive hiding of arbitrary blocks is a planned improvement.

Working with surfaces as the highest-dimensional entities keeps the display fast. Surfaces can also be rendered as solid, to check visually that they properly close the geometry. This is shown in Figure 7.

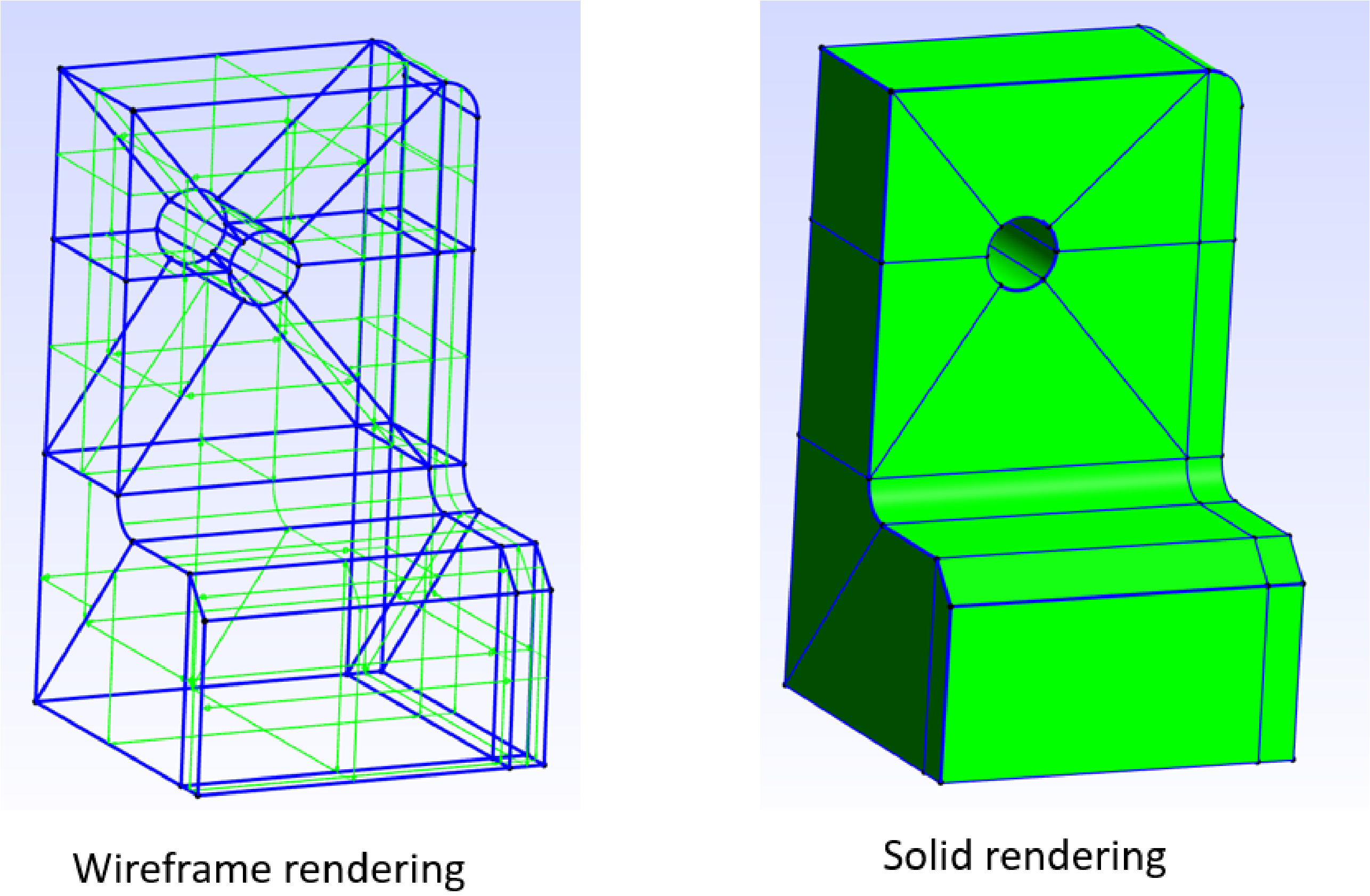

*Figure 7. Surface rendering: Wireframe mode facilitates selecting entities through the surfaces, while solid mode helps verify that the surfaces are properly defined.*

## Replay script

Every operation performed on the CAD is appended to a Python script, `replay.py`, as a call to the HexaMSH core library:

```python
hexamshcore.initializeGmsh()
hexamshcore.initializeCAD()
# --- projectPointOnCurve ---
hexamshcore.projectPointOnCurve(25, 71)
# --- splitVolumeByPointLoop ---
hexamshcore.splitVolumeByPointLoop([19, 27, 36, 14])
# --- meshCAD ---
hexamshcore.meshCAD(first_mesh=False)
hexamshcore.writeMesh()
```

This script serves three purposes:

- First, it makes the work reproducible and allows a partial replay to resume a session.

- Second, it implements **undo**: in Gmsh 4.15.2, going back to the previous CAD removes the last operation from the script and replays the remaining ones; this can be slow for long sessions but is robust, since OpenCASCADE operations are deterministic. With Gmsh 5, the possibility of saving entity tags in the XAO file should allow a snapshot of the CAD to be stored after each operation and an earlier state to be reloaded quickly for undo.

- Third, and most importantly for industrial design, the script can be replayed on **any geometry with the same topology**, including variants of a parametric CAD model. This enables meshes for an entire design of experiments to be generated without further manual intervention. Replay depends on entity numbering remaining consistent across variants, which is generally the case when their topology is identical and the operations are deterministic. This capability therefore depends on the CAD model's parametrization and topology.

# Design principles

Beyond the individual operations, a few principles guide the implementation of HexaMSH.

- **Surfaces as the working entities.** Volumes are discarded at start-up and rebuilt at the end (see Defeaturing). Every operation therefore acts on a lighter model, and the display remains fast.
- **Interpolate rather than approximate.** New entities must stay on the original geometry. Guide points are sampled on the existing surfaces or curves and projected back onto them, and new curves are built with *interpolating* splines, which pass through these points, rather than with B-splines defined by control points, which do not. The new entities therefore follow the original shape up to the sampling resolution.
- **Reduce the scope of Boolean operations, and never at the expense of correctness.** The candidate filter is built to be conservative: its margin accounts for the sampling error of the point clouds, and when sampling is inconclusive the surface is kept. A candidate can be processed unnecessarily, but a true candidate is not dropped silently.
- **Rebuild when fragmenting is unreliable.** Cutting a curved surface with OpenCASCADE can fail because of tolerances; the surface is then rebuilt on both sides of the cutting curve, constrained by guide points. Likewise, if a guided surface filling fails, a plain filling is attempted.
- **Deterministic and traceable.** Every operation is explicit, deterministic and recorded, which is what makes undo and replay possible.

The numerical parameters of these operations, such as the number of interpolation points of a cutting curve or of guide points on a surface, the resolution of the sampling grids, the proximity threshold, and the number of threads used for distance computations, are empirical defaults that can be changed.

# Results

## Tutorial workpieces

The three tutorial workpieces shown in Figure 8 illustrate HexaMSH's partitioning workflow. They are demonstration geometries rather than real-life industrial CAD models, and require no defeaturing. Their purpose is to show how the available partitioning operations can efficiently produce blocks suitable for structured hexahedral meshing. These examples therefore demonstrate the partitioning capabilities of HexaMSH, rather than a complete industrial defeaturing workflow.

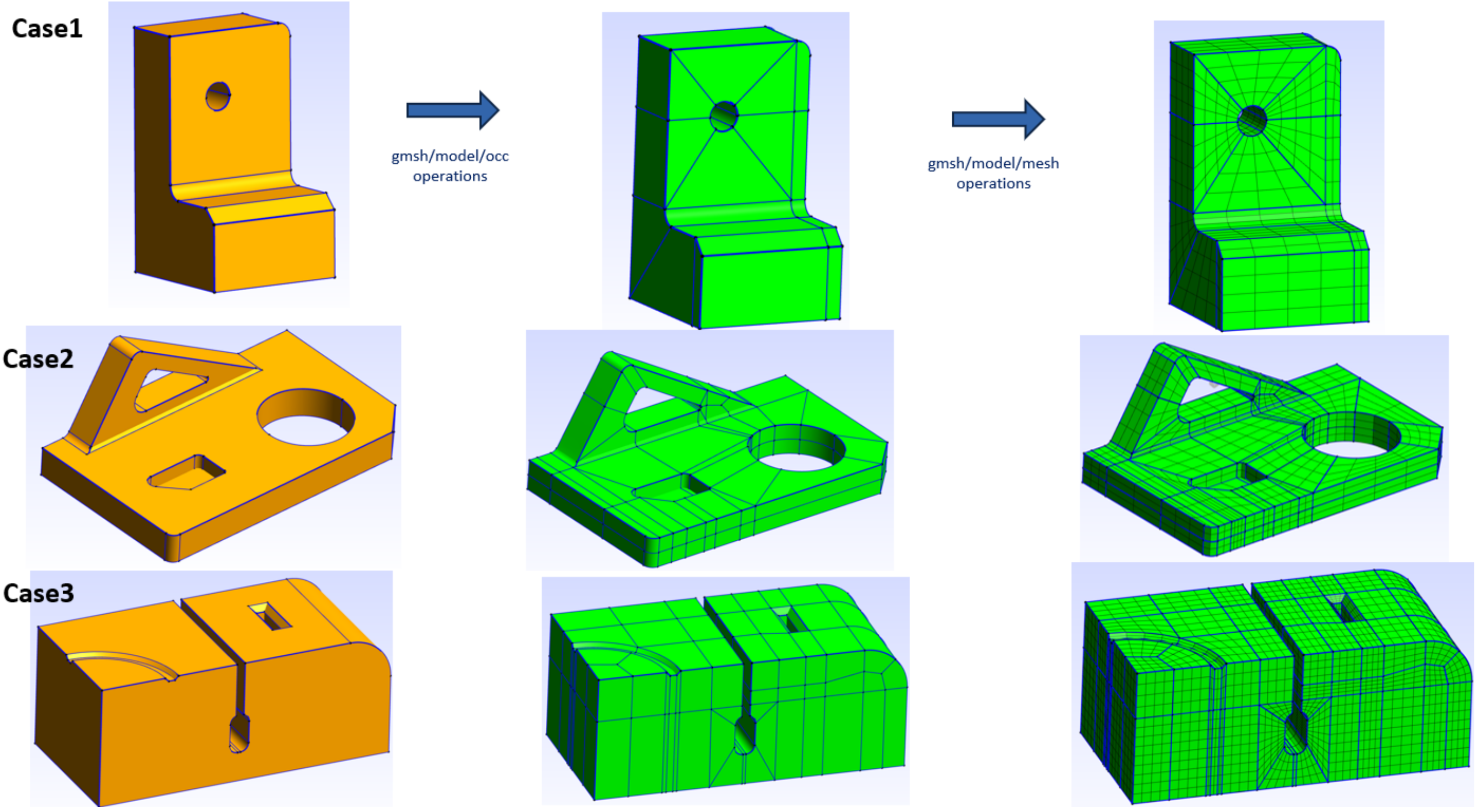

*Figure 8. Three workpieces used in the tutorials of HexaMSH.*

Each workpiece was partitioned manually using HexaMSH core operations. The corresponding performance results are shown in Table 2.

| Case | User time | Number of blocks (partitions) | Number of hexamshcore operations | Machine-time to fully replay the pipeline |
| ---: | ---: | ---: | ---: | ---: |
| 1 | ~3min | ~15 | ~30 | ~2s |
| 2 | ~10/15min | ~100 | ~110 | ~15s |
| 3 | ~10/15min | ~110 | ~200 | ~15s |

*Table 2. Associated performances for each workpiece processing.*

### Cost of OpenCASCADE operations and multithreading

To understand where the computation time goes and how much multithreading helps, we profiled (cProfile, visualized with Snakeviz) the replay on tutorial workpiece3 (case3 in the previous section). All calculations were performed on Windows using an Intel Core Ultra 7 165H processor with 16 cores.

Its replay performs about 200 HexaMSH operations, including 116 calls to the Gmsh/OpenCASCADE `fragment` operation. Gmsh was run with `General.NumThreads = n` and `Geometry.OCCParallel = 1` for n = 2 to 16, each configuration being run five times. The reference sequential test (n = 1) runs with `General.NumThreads = 1` and `Geometry.OCCParallel = 0`, also five times. Results are given in Table 3.

| Threads | Total (s) | Total, min–max (s) | OCC `fragment` (s) | `removeAllDuplicates` (s) | Other (s) | Speed-up |
| ---: | ---: | ---: | ---: | ---: | ---: | ---: |
| 1 (sequential) | 11.8 | 11.7–12.4 | 3.6 | 4.0 | 4.3 | 1.00 |
| 2 | 7.7 | 7.4–12.6 | 1.7 | 1.4 | 4.7 | 1.53 |
| 4 | 6.9 | 6.7–7.5 | 1.4 | 1.3 | 4.1 | 1.72 |
| 6 | 6.7 | 6.4–6.8 | 1.4 | 1.3 | 4.0 | 1.78 |
| 8 | 6.6 | 6.6–6.7 | 1.4 | 1.3 | 3.9 | 1.78 |
| 10 | 6.7 | 6.6–6.9 | 1.4 | 1.3 | 4.0 | 1.78 |
| 12 | 7.1 | 6.9–7.2 | 1.5 | 1.3 | 4.3 | 1.67 |
| 14 | 7.5 | 7.0–7.8 | 1.6 | 1.3 | 4.6 | 1.57 |
| 16 | 7.0 | 6.6–13.3 | 1.5 | 1.3 | 4.2 | 1.70 |

*Table 3. Profiled computation time of the replay of tutorial workpiece 3 as a function of the number of threads (median of five runs for each column; the speed-up is relative to the sequential run). The `fragment` and `removeAllDuplicates` columns are the times spent in the corresponding Gmsh/OpenCASCADE calls (116 and 17 calls); "Other" is the remainder of the profiled time. The maximum values at 2 and 16 threads (12.6 s and 13.3 s) are isolated outliers, probably due to other processes running on the machine, and do not affect the medians.*

The total time decreases from 11.8 s to about 6.6 s, i.e. a speed-up of about 1.8, and most of this gain is already obtained with two threads (1.5). The differences between 6, 8 and 10 threads are not significant (the ranges of the five runs overlap), and the total time increases slightly beyond 10 threads (7.1 s with 12 threads and 7.5 s with 14 threads, i.e. 8% to 14% above the best configurations). Only two operations are accelerated: `fragment` (3.6 s to 1.4 s) and the removal of duplicate entities (4.0 s to 1.3 s). The remaining 4 s, made of surface filling, synchronization of the OpenCASCADE model with Gmsh and Python overhead, does not depend on the number of threads. The `fragment` calls of this case are short (about 31 ms each in the sequential run), which probably limits the amount of work that can be shared between threads.

This is consistent with the profiling reported in an ongoing upstream work on Boolean operations on many B-spline faces, which identifies serial steps (such as block making and shell splitting) as significant costs for large models (mawoznia, 2026). Reducing the scope of each fragmentation, as described above, is therefore much more effective than increasing the number of threads. Conversely, independent distance queries can be distributed over threads by HexaMSH itself, which does not depend on the parallel algorithms of OpenCASCADE. Finally, point insertion could probably be implemented without a Boolean operation, by splitting the curve and rebuilding the adjacent surfaces, which is a possible improvement.

## Limitations

- **Human effort.** HexaMSH does not automate the workflow. Processing complex geometries can take several days of interactive work—similar to using commercial tools—and mesh quality depends on the user's understanding of the geometry and its physics.

- **Defeaturing.** Rebuilt surfaces do not retain the curvature of the removed entities, while merged surfaces only approximate the original shape using guide points. OpenCASCADE operations may also fail on geometries with difficult tolerances.

- **Structured meshes only.** HexaMSH produces conforming, fully structured multiblock meshes. Node counts propagate between blocks and may require unnecessarily fine discretization in some regions. In addition, three-sided surfaces and wedges must be subdivided, increasing the number of blocks.

- **Replay.** Replaying a script on a different geometry requires the topology and entity numbering to remain unchanged. This can be difficult to guarantee for configured CAD models.

- **Platform.** User interaction depends on keyboard and mouse hooks provided by the Python packages `keyboard` and `pynput`. Their availability and permission requirements vary by operating system; HexaMSH has been tested on Windows and Linux. Results may also vary with the versions of Gmsh and OpenCASCADE.

## Future work

- **Periodicity.** In a structured hexahedral mesh, opposite faces normally correspond node to node, so periodicity should be relatively easy to add. Gmsh supports periodicity on surfaces, but defeaturing rarely leaves periodic surfaces, so a *discrete* periodicity, defined on the mesh rather than on the CAD, would be needed.

- **Smoothing.** Gmsh can smooth meshes within individual blocks, but not across block boundaries while preserving the geometry's external contours. Such cross-block smoothing could reduce the visible imprint of the partitioning and, in some cases, large variations in mesh size; this remains an open challenge.

- **Automation.** Defeaturing and partitioning are currently user-driven. Since each action is an explicit command recorded in a script, LLM-based agents could eventually assist with these tasks and potentially enable fully automated generation of structured hexahedral meshes for industrial applications.

- **Implementation language and portability.** Python makes it easy to prototype, test and collaborate, and should not hurt performance noticeably, since the heavy computations are done in C++ by OpenCASCADE and the Gmsh library, with NumPy and SciPy (Harris et al., 2020; Virtanen et al., 2020) for the geometric tests. The only part where interpreted loops could matter is the detection of meshable blocks, which remains to be profiled on large models. A WebAssembly version (Haas et al., 2017) would require rebuilding the whole interface, including the CAD rendering; given the promises of the Gmsh 5 dev interface, this is not a blocking point today.

## Conclusion

HexaMSH works well on intermediate or industrial CAD models, provided the defeaturing is not overly complex. Some geometries may require several days of manipulation, but they lead to a clean defeaturing and a valid blocking, so that complex tasks become feasible at the cost of long interactive sessions. The human time required is comparable to that of an equivalent ICEM CFD or Abaqus workflow, with the benefits of an open licence (BSD-3), of the complete traceability offered by the replay script and of the direct access to the Gmsh/OpenCASCADE entities. HexaMSH is open to collaboration, and contributions are welcome.

**Availability.** HexaMSH is installed with `pip install hexamsh` and started with `hexamsh my_cad.stp`. Source code and documentation, including three step-by-step tutorials: https://github.com/michelin/HexaMSH.

## References

- Belytschko, T., Liu, W. K., Moran, B., & Elkhodary, K. I. (2014). *Nonlinear Finite Elements for Continua and Structures* (2nd ed.). Wiley.
- Bentley, J. L. (1975). Multidimensional binary search trees used for associative searching. *Communications of the ACM*, 18(9), 509–517.
- FLTK Project. (n.d.). *FLTK documentation*. https://www.fltk.org/documentation.php
- Benzley, S. E., Perry, E., Merkley, K., Clark, B., & Sjaardema, G. (1995). A comparison of all-hexahedral and all-tetrahedral finite element meshes for elastic and elasto-plastic analysis. *Proceedings of the 4th International Meshing Roundtable*, Sandia National Laboratories, 179–191.
- Gao, X., Jakob, W., Tarini, M., & Panozzo, D. (2017). Robust hex-dominant mesh generation using field-guided polyhedral agglomeration. *ACM Transactions on Graphics*, 36(4), 1–13. https://doi.org/10.1145/3072959.3073676
- Geuzaine, C., & Remacle, J.-F. (2009). Gmsh: A 3-D finite element mesh generator with built-in pre- and post-processing facilities. *International Journal for Numerical Methods in Engineering*, 79(11), 1309–1331. https://doi.org/10.1002/nme.2579
- Geuzaine, C., & Remacle, J.-F. (n.d.). *Gmsh Reference Manual*, development documentation. https://gmsh.info/dev/doc/texinfo/gmsh.html (accessed [date]).
- Gordon, W. J., & Hall, C. A. (1973). Transfinite element methods: Blending-function interpolation over arbitrary curved element domains. *Numerische Mathematik*, 21(2), 109–129. https://doi.org/10.1007/BF01436298
- Gregson, J., Sheffer, A., & Zhang, E. (2011). All-hex mesh generation via volumetric PolyCube deformation. *Computer Graphics Forum*, 30(5), 1407–1416. https://doi.org/10.1111/j.1467-8659.2011.02015.x
- Haas, A., Rossberg, A., Schuff, D. L., Titzer, B. L., Holman, M., Gohman, D., Wagner, L., Zakai, A., & Bastien, J. F. (2017). Bringing the web up to speed with WebAssembly. *Proceedings of the 38th ACM SIGPLAN Conference on Programming Language Design and Implementation (PLDI)*, 185–200.
- Harris, C. R., Millman, K. J., van der Walt, S. J., et al. (2020). Array programming with NumPy. *Nature*, 585, 357–362. https://doi.org/10.1038/s41586-020-2649-2
- Hughes, T. J. R. (1987). *The Finite Element Method: Linear Static and Dynamic Finite Element Analysis*. Prentice-Hall.
- mawoznia. (2026). *Modeling - Speed up and bound the memory of Boolean operations on many B-spline faces* (OCCT pull request #1750, draft, not merged). Open CASCADE SAS. https://github.com/Open-Cascade-SAS/OCCT/pull/1750 (accessed 18 November 2026).
- Maréchal, L. (2009). Advances in octree-based all-hexahedral mesh generation: Handling sharp features. *Proceedings of the 18th International Meshing Roundtable*, Springer, 65–84. https://doi.org/10.1007/978-3-642-04319-2_5
- Meshkat, S., & Talmor, D. (2000). Generating a mixed mesh of hexahedra, pentahedra and tetrahedra from an underlying tetrahedral mesh. *International Journal for Numerical Methods in Engineering*, 49(1–2), 17–30.
- Pietroni, N., Campen, M., Sheffer, A., Cherchi, G., Bommes, D., Gao, X., Scateni, R., Ledoux, F., Remacle, J.-F., & Livesu, M. (2023). Hex-mesh generation and processing: A survey. *ACM Transactions on Graphics*, 42(2), Article 16. https://doi.org/10.1145/3554920

- Reberol, M., Georgiadis, C., & Remacle, J.-F. (2021). Quasi-structured quadrilateral meshing in Gmsh – a robust pipeline for complex CAD models. *arXiv:2103.04652*.
- Shepherd, J. F., & Johnson, C. R. (2008). Hexahedral mesh generation constraints. *Engineering with Computers*, 24(3), 195–213. https://doi.org/10.1007/s00366-008-0091-4
- Sokolov, D., Ray, N., Untereiner, L., & Lévy, B. (2017). Hexahedral-dominant meshing. *ACM Transactions on Graphics*, 36(4). https://doi.org/10.1145/3072959.2930662
- Tarini, M., Hormann, K., Cignoni, P., & Montani, C. (2004). PolyCube-Maps. *ACM Transactions on Graphics*, 23(3), 853–860. https://doi.org/10.1145/1015706.1015810
- Thakur, A., Banerjee, A. G., & Gupta, S. K. (2009). A survey of CAD model simplification techniques for physics-based analysis applications. *Computer-Aided Design*, 41(2), 65–80. https://doi.org/10.1016/j.cad.2008.11.009
- Thompson, J. F., Warsi, Z. U. A., & Mastin, C. W. (1985). *Numerical Grid Generation: Foundations and Applications*. North-Holland.
- Virtanen, P., Gommers, R., Oliphant, T. E., et al. (2020). SciPy 1.0: Fundamental algorithms for scientific computing in Python. *Nature Methods*, 17, 261–272. https://doi.org/10.1038/s41592-019-0686-2
- Open CASCADE SAS. (n.d.). *Open CASCADE Technology: Documentation*. https://dev.opencascade.org/doc/overview/html/
- ANSYS, Inc. (2026). *ICEM CFD User's Manual* (Release 2026 R1). https://ansyshelp.ansys.com/public/account/secured?returnURL=%2Fpublic%2FViews%2FSecured%2Fcorp%2Fv261%2Fen%2Ficm_user%2Fiuser_intro.html
- Dassault Systèmes. (2016). *Abaqus/CAE User's Guide* (Version 2016). http://130.149.89.49:2080/v2016/books/usi/default.htm?startat=pt03ch17s08s01.html
- Altair Engineering. (2022). *HyperMesh 2022.3 documentation: Hexahedral meshing*. https://2022.help.altair.com/2022.3/hwdesktop/hwx/topics/pre_processing/meshing/meshing_hex_c.htm